\documentclass{lmcs}
\usepackage{amssymb,graphicx,booktabs}
\usepackage{algorithm,algpseudocode}
\usepackage{hyperref}
\newcommand{\Z}{\mathbb{Z}}
\begin{document}
\title[Zero-reachability in integer recurrences]{Zero-Reachability in a Family of Sign-Dependent Second-Order Integer Recurrences: Arithmetic Criteria and Decidable Classes}
\author[S. K. Dubey]{Shiv Kishan Dubey}
\address{Department of Computer Science, Dr.~Ambedkar Institute of Technology for Handicapped, Kanpur, Uttar Pradesh, India}
\email{skd@aith.ac.in}
\ACMCCS{Theory of computation $\rightarrow$ Computability.}

\begin{abstract}
We consider the problem of zero reachability for a class of second order integer recurrences where the coefficients depend on the sign according to two positive integers $k$ and $m$. We present a polynomial bit time procedure (using integer power test) for the case $k\le m$. We give a necessary and sufficient condition expressed in terms of integer arithmetic for the presence of a zero-free periodic direction (return word $B(BA)^p$ for some $p$ computed by an integer recurrence) and a stopping criterion using quadratic bound, determinant divisibility and modulo properties which can be applied without looking for a periodic direction. Combining these results with existing methods for finding periodic directions and invariant regions we get decidability for all prime values of m except possibly for $(k,m)=(6,3)$ and $(9,5)$. This covers all cases except those lying inside a hard zone. Inside this hard zone, an exhaustive exact-arithmetic enumeration shows that 19,074 of the 20,058 pairs $(k,m)$ with $1\le k,m\le 1000$ are covered by our criteria. The general problem is not settled by these criteria.
\end{abstract}


\maketitle

\section{Introduction}\label{sec:intro}

Let $k,m$ be positive integers and let $u_0,u_1\in\Z$. We study the recurrence equation
\begin{equation}\label{eq:rec}
u_{n+2}=
\begin{cases}
-u_{n+1}-u_n, & u_{n+1}\ge 0,\\[2pt]
-k\,u_{n+1}-m\,u_n, & u_{n+1}<0.
\end{cases}
\end{equation}
The problem of \emph{zero-reachability} asks whether $u_n=0$ for some $n\ge 0$. The process of direct iteration detects a zero if one occurs, but does not in general supply a stopping condition for a zero-free orbit. The similar question is raised for the termination problem within the deterministic loop (simultaneous assignments).
\begin{center}
\begin{minipage}{0.62\textwidth}
\begin{algorithmic}
\While{$x\neq 0$}
  \If{$y\ge 0$} $(x,y)\gets(y,\,-x-y)$
  \Else\ $(x,y)\gets(y,\,-mx-ky)$
  \EndIf
\EndWhile
\end{algorithmic}
\end{minipage}
\end{center}
Without branching, the question concerns a fixed second-order linear recurrence, and zero-reachability for linear recurrences of order at most four is decidable \cite{MST84,Ver85}.
Here the matrix applied at each step depends on the evolving state.
The state map is two-dimensional and piecewise linear, while its scalar first-return map has fractional-linear branches and one affine branch.
This distinguishes the present setting from reachability for one-dimensional piecewise-affine maps \cite{BKP18,GKO23}. Reachability for general two-dimensional piecewise-affine maps is undecidable \cite{KCG94}, so the decision procedures below necessarily exploit the special structure of \eqref{eq:rec}: two linear branches, positive homogeneity and integer coefficients.

\subsection{The hard zone}
Write $j=k-m$ and $q=j-1$.
\begin{defi}\label{def:hard}
The \emph{hard zone} consists of the pairs $(k,m)$ with $j\ge 2$, \ $q^2<4m$ and $m<j(j-1)$.
\end{defi}

\begin{lem}[Partition]\label{lem:partition}
Every pair $(k,m)$ outside the hard zone satisfies at least one of: $k\le m$; \ $j=1$; \ $j\ge 2$ and $q^2\ge 4m$; \ $j\ge 2$ and $m\ge j(j-1)$.
Each of these regions is covered by a decision procedure of this paper (Theorem~\ref{main:A}, Theorem~\ref{thm:resonance}, Theorem~\ref{thm:K3}, Theorem~\ref{thm:K71}, respectively).
\end{lem}
\begin{proof}
Immediate from Definition~\ref{def:hard}.
\end{proof}

\subsection{Main results}
\begin{thm}\label{main:A}
Zero reachability problem for $1\le k\le m$ is decidable in polynomial bit-time. In case $m>1$ this comes down to testing the initial state and cuts on returning-state and then to test if given integer division is a positive power of $m$.
\end{thm}

\begin{thm}\label{main:B}
For $(k,m)$ in the hard zone let $S_0=0$, $S_1=1$, $S_{i+1}=qS_i-mS_{i-1}$ where $p$ is the smallest $i\ge1$ such that $S_{i+1}\le 0$ and put \[
\tau=(m-kq)S_p+mkS_{p-1},\qquad E=(k-1)S_p-mS_{p-1}.
\] Then the word $B(BA)^p$ has a zero-free periodic direction iff 
\[
S_{p+1}<0,\qquad \tau>0,\qquad \tau^2\ge 4m^{p+1},\qquad E>0.
\] Now when this holds then reachability to zero from any integer point is decidable.
\end{thm}

\begin{thm}\label{main:C}
Consider $D$ to be the product over all prime powers $\ell^{v_\ell(m)}$ where $\ell$ divides $m$ but not $k(k-1)$ and $J=4m^2+4k^2-4k+4-4mk+2m$. Then if 
\[
D>1,\qquad D^5>m^2,\qquad J^2D^5<9\,(D^5+m^2)^2,
\] zero-reachability is decidable for every integer initial state, with an explicit bound on the number of return blocks. No periodic directions are used in the proof.
\end{thm}

\begin{thm}\label{main:D}
For every prime $m$ and every positive integer $k$, zero-reachability is decidable for every integer initial state, except possibly at $(k,m)=(6,3)$ and $(9,5)$.
\end{thm}

\subsection{Scope and organization}
The result of Theorem~\ref{main:B} gives one class (family) of periodic directions but is not a necessary condition for decidability.  From Lemma~\ref{lem:partition} it follows that the only thing left to be shown is about the hard zone (for $1\le k,m\le 1000$ there are 20,058 pairs in the hard zone, 19,074 of them being covered by the uniform criteria (Section~\ref{sec:combined})). The remaining 984 pairs are not covered by the uniform criteria; this does not show that any of them is undecidable. The structure of returns is discussed in Section~\ref{sec:state} and the general decision procedure in Section~3. Invariant regions and periodic directions are considered in Sections~4--6. The arithmetic part of the proof is given in Section~7. Sections~8--9 give the combination of all results and formulate the remaining problem. 

\begin{figure}[t]
\centering
\includegraphics[width=0.78\textwidth]{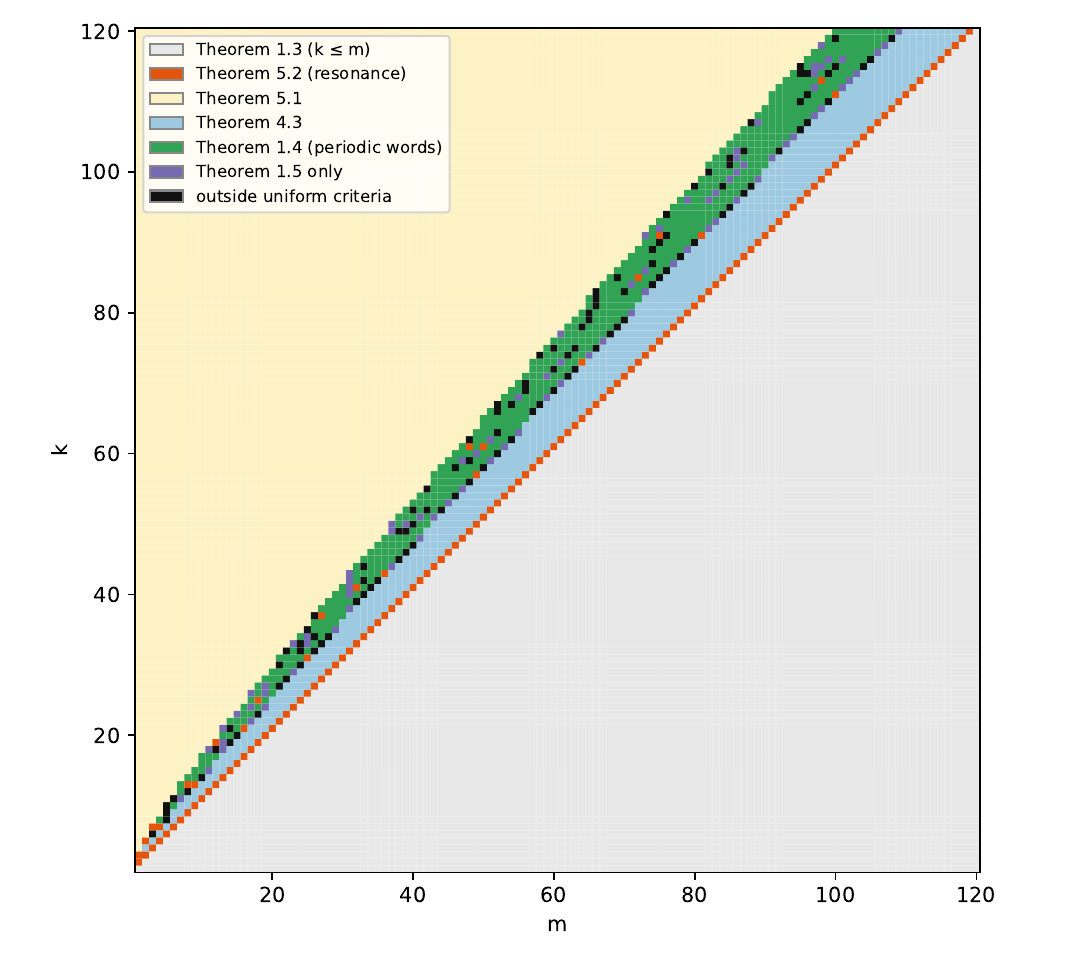}
\caption{Regions of parameters $1\le k,m\le 120$ classified according to the applicable theorems among Theorem~\ref{main:A}, Theorem~\ref{thm:resonance}, Theorem~\ref{thm:K3}, Theorem~\ref{thm:K71}, Theorem~\ref{main:B} and Theorem~\ref{main:C}. Black region of cells(squares) correspond to cases where none of these theorems apply. The two examples from Appendix A are omitted.}
\label{fig:regions}
\end{figure}

\subsection{Related work}
The second order difference equations $a_{n+2}=\lambda|a_{n+1}|+\mu a_{n+1}-a_n$ have been investigated by Beardon, Bullett and Rippon \cite{BBR95} where different classes of periodic maps were found. Lagarias and Rains \cite{LR05a,LR05b} investigated the corresponding area preserving maps $T_{ab}(x,y)=(F_{ab}(x)-y,x)$ where $F_{ab}(x)=ax$ if $x\ge0$ and $bx$ if $x<0$ via the ray map, rational rotation numbers and invariant circles. Boundedness and periodicity of other non-linear recurrence relations was considered by Cs\"ornyei and Laczkovich \cite{CL01}.

The recurrence for $m=1$ is an example of this class of area preserving recurrences with parameters $a=-1$, $b=-k$. This means in terms of \cite{BBR95} that $\mu=-(k+1)/2$, $\lambda=(k-1)/2$ and hence $\mu^2-\lambda^2=k$. So the $m=1$ case of Theorem~\ref{thm:resonance} gives the periodicity condition from \cite{BBR95} (Remark~\ref{rem:bbr}).
For $m>1$ the determinants of the branch matrices are 1 and $m$ respectively, thus the planar map is not area preserving anymore and periodicity of a direction does not necessarily lead to periodicity of the associated integer point. We are interested in termination algorithms for the problem of zero reachability instead of characterisation of periodic/bounded behaviour. Positive ray description and periodic directions are well known techniques which are used in these papers.

The arithmetic approach to reachability problem of one dimensional piecewise affine maps using $p$-adic norms and weights was introduced by Bournez, Kurganskyy and Potapov \cite{BKP18}. Ghahremani, Kelmendi and Ouaknine \cite{GKO23} have shown that reachability problem is decidable for injective one dimensional piecewise affine maps with two intervals. The scalar first return map of the directional map is not piecewise affine (it is fractional linear) even though the directional map is injective. Reachability problem for piecewise affine maps in two dimensions is undecidable \cite{KCG94}.

In particular, the method from Section~\ref{sec:arith} uses the arithmetic condition involving quadratic growth bound, determinant divisibility of primitive integer states and a quadratic growth bound; it does not require a periodic direction. The method proposed in Section~\ref{sec:tongue} provides an exact integer condition for one class of admissible periodic directions.

\section{State representation and first-return structure}\label{sec:state}
Let $v$ equals $(x,y)^{\mathsf T}$. $F$ be the state map which is equal to $A$ for $y\ge0$ and $B$ for $y<0$. Here 
\[
A=\begin{pmatrix}0&1\\-1&-1\end{pmatrix},\qquad
B=\begin{pmatrix}0&1\\-m&-k\end{pmatrix}.
\]
With the use of words $BA$ means first $B$ then $A$ i.e. the product of matrices $AB$. Note that $A^3=I$, $\det A=1$ and $\det B=m$. Hence $A$ and $B$ are non singular and hence a non zero state will stay non zero (but can become zero in one component).

\subsection{Positive rays}
As $F(cv)=cF(v)$ for $c>0$, $F$ gives rise to a mapping $G(v)=F(v)/\|F(v)\|$ on the unit circle which separates opposite rays. For $y=0$ $B(x,0)^{\mathsf T}=m\,A(x,0)^{\mathsf T}$ and thus $G$ is continuous. It maps the open upper (lower) half of the circle bijectively to the open right (left) half of the circle (the first coordinate is $y$ and each branch are invertible) and the two horizontal rays to the two different vertical rays. Thus $G$ is a bijection and as both determinants are positive it is an orientation preserving homeomorphism of the circle. To be zero reachable is the same as to be reachable from one of the four rays of the coordinate axes.

\subsection{First return to the lower half-plane}
\begin{lem}\label{lem:Asteps}
In at most two $A$-steps a point without zero coordinate occurs in the open lower half plane if there is no zero before that.
\end{lem}

\begin{proof}
For $x,y>0$ the new second coordinate is $-x-y$ which is negative. For $x<0<y$ the new state is $(y,-x-y)$. Either $-x-y<0$ and we are finished or $-x-y>0$ and then both coordinates are positive and we can apply the first case. For $x>0>y$ and for $x,y<0$ state is in the lower half plane.
\end{proof}
From now on, a point in the lower half plane is represented by $(x,-s)$ with $s>0$, and we put 
\[
t=\frac{x}{s},\qquad a=\frac{k-1}{m},\qquad b=\frac{k}{m}.
\]
The $B$-step gives to the point $(-s,z)$ where $z=s(k-mt)$. In particular if $t=0$ there is a zero coordinate, if $t=b$ then $z=0$ and if $t=a$ then $z=s$ and the next $A$-step will lead to $(s,0)$. Now these cases (three \emph{cuts}) are checked before a rule of zero-free return is applied.

\begin{prop}\label{prop:return}
The first return to the lower half plane (excluding the cuts) is given by
\begin{center}
\begin{tabular}{@{}lll@{}}
\toprule
Domain & Return coordinate $R(t)$ & Chronological word\\
\midrule
$t<a$ & $1+\dfrac{1}{k-1-mt}$ & $BA$\\[6pt]
$a<t<b$ & $mt-k+1$ & $BAA$\\[4pt]
$t>b$ & $\dfrac{1}{k-mt}$ & $B$\\
\bottomrule
\end{tabular}
\end{center}
There is one $B$ step and at most two $A$ steps in each zero free return.
\end{prop}
\begin{proof}
If $z<0$, the state $(-s,z)$ is already in the lower half-plane and $R(t)=(-s)/(-z)=1/(k-mt)$.
If $z>s$, one $A$-step gives $(z,s-z)$ with $s-z<0$, so $R(t)=z/(z-s)=1+1/(k-1-mt)$.
If $0<z<s$, two $A$-steps give $(z,s-z)$ and then $(s-z,-s)$, so $R(t)=(s-z)/s=mt-k+1$.
\end{proof}

\begin{rem}
$R$ is a partial map: the cuts terminate the zero-free description. It is the first-return map of the homeomorphism $G$ to the lower semicircle and is injective, but it is not itself a continuous circle map.
\end{rem}

\section{Decidability from periodic directions}\label{sec:monotone}
A direction will be called algebraic if it has a nonzero representative with real algebraic coordinates. Representatives are identified only under positive scaling. All comparisons of algebraic directions below are exact.

\begin{thm}[Decision from a periodic direction]\label{thm:monotone}
Suppose that the directional map $G$ of Section~\ref{sec:state} has a periodic direction with an effectively known positive period $N$ (not necessarily its least period). Then reachability of any finite, effectively given set of algebraic directions from any algebraic initial direction is decidable. In particular, zero-reachability for every integer initial state is decidable.
\end{thm}
\begin{proof}
Put $H=G^N$ and let $\mathcal F=\operatorname{Fix}(H)$. By hypothesis $\mathcal F$ is nonempty. The map $H$ is an orientation-preserving circle homeomorphism.

\smallskip
\noindent\emph{Effective description of the fixed set.}
Enumerate all chronological words of length $N$ over $\{A,B\}$. For a word $w=M_1\cdots M_N$, put $P_0=I$ and $P_i=M_i\cdots M_1$. A nonzero $v$ (as representative) satisfying the word has the property that the second component of $P_{i-1}v$ is positive for $M_i=A$ and negative for $M_i=B$ for all $1\le i\le N$. Normalization to a positive $v$ does not affect this. For such representations $H$ keeps the direction of $v$ iff 
\[
 \det(v,P_Nv)=0,\qquad v^{\mathsf T}P_Nv>0.
\]
The latter inequality rules out a negative multiple. These are polynomials of degree at most two and branch inequalities. On the unit circle this can be described effectively as a finite collection of algebraic points and arcs. One can split the circle into coordinate charts and describe as the solutions of some univariate polynomial inequalities (with strict or nonstrict inequalities) and take the end points of these intervals. The union over all words gives $\mathcal F$. As $H$ is continuous, this set is closed. This also covers the situation where a word fixes an arc.

\smallskip
\noindent\emph{Reduction of the target set.}
Consider the finite effective algebraic set 
\[
 Z_N=\bigcup_{r=0}^{N-1}G^{-r}(Z).
\] where $Z$ is the finite target set. For each element of the target we can take the positive ray which satisfies the branch condition after applying $A^{-1}$ and $B^{-1}$. By bijectivity there is only one inverse direction. By iteration we get all the inverse images. Since every nonnegative time can be written as $nN+r$, $0\le r<N$, it follows that the orbit of the original system intersects $Z$ iff the $H$-orbit intersects $Z_N$.

\smallskip
\noindent\emph{Decision on complementary arcs.}
Suppose that $\xi$ is the starting direction. In case when $\xi\in\mathcal F$ then the $H$ orbit is constant and membership in $Z_N$ decides the question. If not let $J$ be the connected component of the complement of $\mathcal F$ which contains $\xi$. Then the end points of $J$ are fixed by $H$ and since $H$ preserves the orientation we have $H(J)=J$. If $\mathcal F$ is just one point then the two end points of the ordered open arc correspond to this point and everything remains the same.

Order $J$ in the positive circular sense in this orientation. There is no point in $J$ where the function which gives the distance of $H$ in a interval coordinate vanishes. So either $H(t)>t$ for all $t\in J$ or $H(t)<t$ for all $t\in J$ depending on whether $H(\xi)$ is greater or smaller than $\xi$. The sequence is monotonically increasing/decreasing and tends to the end of the interval in the direction of movement since otherwise there would exist a fixed point inside $J$ due to continuity.

Ignore points which are not in $J$ and points which are behind the point $\xi$ in the direction of movement. Points at the end are not reachable from $J$ because $H(J)=J$. If the target is $\xi$ then we can immediately say yes. In other cases one has to move along $H$ until either the target is reached or exceeded in the arc order. This procedure will terminate because the target is between $\xi$ and the final point. Everything here is purely algebraic. Return YES if the target is reached and NO otherwise (if all targets were eliminated). Decidability follows from finiteness of the set of targets and the above discussion.

In case of zero reachability just look at the two starting values. Else use the algorithm with the four directions of axes as $Z$.
\end{proof}

\begin{rem}
There is no need for different eigenvalues or a rate of convergence in the proof. In particular it covers the case of periodic directions due to repeated positive eigenvalues. In the case when $G^N$ is the identity the fixed set is the whole circle and one only has to check the first $N$ states. We make no claim about the complexity of the algorithm in general.
\end{rem}

\begin{cor}\label{cor:worddecision}
Let a finite chronological word of length $N$ admit an effectively computable algebraic vector $v\ne0$ that follows this word and satisfies $P_Nv=\lambda v$ for some $\lambda>0$. Then the problem of zero reachability from any integer starting point is decidable. 
\end{cor}
\begin{proof}
Since scaling by positive constants does not influence branching decisions, $G^N$ determines the direction of $v$. Now Theorem~\ref{thm:monotone} can be applied.
\end{proof}
The possible eigenvalues and eigenvectors for the integer word matrices considered here can be found from equations of degree at most two. The condition of being admissible is given by the finite sequence of branch inequalities. In the case of a scalar matrix the existence of an admissible direction is decided by the branch domain itself.

\begin{rem}\label{rem:rational}
(i) If the starting point is an integer then all points in the $H$ orbit are rational and for the target set consisting of the coordinate axes all elements of $Z_N$ are rational as well because only integer matrices $A,B$ and their inverse are involved. Irrationalities up to degree two may appear only in the end points of the arc $J$, i.e. in $\mathcal F$. 
(ii) It does not matter if the periodic direction lies on one of the coordinate axes for the validity of Theorem~\ref{thm:monotone} or Corollary~\ref{cor:worddecision} because $G$ is defined on all directions and thus decidability holds even for periodic directions which go along a coordinate axis. The zero-free condition in Theorem~\ref{main:B} refers to a property of the word $B(BA)^p$ and is not a hypothesis required for decidability.
\end{rem}

\section{Invariant regions}\label{sec:invariant}
\subsection{The region \texorpdfstring{$k\le m$}{k <= m}}
\begin{thm}\label{thm:U1}
For $1\le k\le m$, zero-reachability is decidable in polynomial bit-time.
\end{thm}
\begin{proof}
Check the initial coordinates and use Lemma~\ref{lem:Asteps} to reach the lower half-plane, checking for zero at each step. If $m=1$, then $k=1$ and $A=B$, so $A^3=I$ gives the decision by finite iteration. Assume henceforth that $m>1$.

Apply the cuts and return coordinate of Proposition~\ref{prop:return}.
\[
 U=(-\infty,0)\cup(1,\infty)
\] is an invariant region and zero-free because $BA$ maps points smaller than 0 into numbers larger than $1$ while $B$ maps numbers larger than $1$ into negative numbers (because $b\le1$). By looking at the cuts $0,a,b$ one sees that all other points which are not in $U$ and $I=(a,b)$ go to negative numbers or above 1 respectively (i.e. they are in $(0,a)$ or in $(b,1]$). The former maps has a value greater than $1$ and the latter to a negative value. Thus these inputs cannot reach zero. On $I$ the return function is given by $R(t)=mt-k+1$ and has affine fixed point $t_*=(k-1)/(m-1)$. Note that this fixed point is inside $I$ if and only if $1<k<m$. for $k=1$ it equals the lower cut, and for $k=m$ it equals the upper cut. For an input $t=x/s\in I$, with $s>0$, put 
\[
 \Delta=(m-1)x-(k-1)s.
\] 
While staying in $I$ the points have coordinates 
\[
 t_n=t_*+m^n(t-t_*).
\] In particular if $\Delta=0$ then the direction is fixed and zero free. Otherwise the distance to $t_*$ grows by a factor $m$ on each return. For $\Delta<0$ the only possible cut reached before leaving $I$ is $a$, and for $\Delta>0$ it is $b$. Substituting these cuts into the formula for $t_n$ gives, respectively,
\[
 m^{n+1}|\Delta|=s(k-1),\qquad
 m^{n+1}\Delta=s(m-k).
\]
Conversely, if either equality holds for the corresponding sign and an integer $n\ge1$, all earlier iterates lie strictly between the initial coordinate and the indicated cut, hence in $I$. The case $n=0$ would place $t$ itself on a cut, which has already been excluded; hence a successful test always has exponent $r=n+1\ge2$. A return leaving $I$ without hitting a cut lies in $(0,1)$, because $R(I)=(0,1)$, and subsequently enters $U$. The complete test on $I$ is therefore
\[
\begin{array}{c|l}
\Delta<0 & s(k-1)/|\Delta|\text{ is a positive integer power of }m\\
\Delta>0 & s(m-k)/\Delta\text{ is a positive integer power of }m\\
\Delta=0 & \text{NO}.
\end{array}
\]
In the first two rows the answer is YES exactly when the stated test succeeds. A positive integer power here means $m^r$ with integer $r\ge1$. Test divisibility first, then repeatedly divide the positive quotient by $m$ until it equals $1$ or is no longer divisible. The quotient must be at least $m$. The number of divisions is bounded by the bit length of the quotient. All quantities before this test are obtained by a bounded number of integer arithmetic operations on the input, including the at most two initial $A$-steps. Their bit lengths are polynomial in the input bit length, and ordinary integer arithmetic gives polynomial bit-time. This proves Theorem~\ref{main:A}.
\end{proof}

\begin{rem}
For $(k,m)=(3,5)$ and initial state $(13,-25)$, the input lies in $I=(2/5,3/5)$ and $\Delta=2$. The quotient $25(5-3)/2=25=5^2$ gives YES. Indeed the first return coordinate is $3/5$, the upper cut.
\end{rem}

\subsection{A second invariant region}
Write $j=k-m\ge2$ and put
\[
 L=a-\frac1{j-1},\qquad H=a-\frac1j,
 \qquad J_0=(L,H).
\]
The following composite rule will also be used in the next subsection. For $t\in J_0$, the first return is of type $BA$ and its image belongs to $(a,b)$: this follows by substituting $L,H$ into the increasing function $f(t)=1+1/[m(a-t)]$. The next return is of type $BAA$. Their composite is
\begin{equation}\label{eq:compositeh}
 \eta(t)=1-j+\frac1{a-t},\qquad \eta(J_0)=(0,1).
\end{equation}

\begin{thm}\label{thm:K71}
If $j=k-m\ge2$ and $m\ge j(j-1)$, zero-reachability is decidable. For fixed parameters the number of return blocks needed is $O(1+\log \mathcal H_0)$, where $\mathcal H_0$ is the maximum of $1$ and the absolute values of the initial coordinates.
\end{thm}
\begin{proof}
Check initial zeros and reach the lower half-plane as before. Here $a>1$. The set
\[
 V=(-\infty,0)\cup(1,a)\cup(b,\infty)
\]
is zero-free and invariant. In fact, the three intervals map cyclically into one another in the displayed order. The first image is $(1,k/(k-1))\subset(1,a)$, since $m(j-2)+(j-1)^2>0$. The second image is $(j/(j-1),\infty)\subset(b,\infty)$, since $m\ge j(j-1)$. The third image is $(-\infty,0)$. Thus the cyclic itinerary is $BA,BA,B$.

After checking cuts, the remaining inputs are in $(0,1]$ or $(a,b)$. The latter maps into $(0,1)$. We have $0<L<H\le1$. 
On $(0,L)$ it lies in $(1,a)$, at $L$ it is $a$, at $H$ it is $b$ and on $(H, 1]$ (if it exists) it lies in $(b,\infty)$. So we only need to consider iterations of $\eta$ as long as the variable stays in $J_0$.

First assume that $m>j(j-1)$ which implies $H<1$. As $\eta(L)=0<L$ and $\eta(H)=1>H$ (with the continuous extension at the endpoints) one has a fixed point $t_\circ\in J_0$. It is given by $(t_\circ+j-1)(a-t_\circ)=1$. For $t\in J_0$,
\[
 \eta(t)-t_\circ=(t-t_\circ)(\eta(t)+j-1)(t_\circ+j-1).
\] where the factor on the right is larger than $\lambda=(j-1)(t_\circ+j-1)>1$. This shows also uniqueness of $t_\circ$ in $J_0$. The fixed point is free of zeros. All other points leave $J_0$ in finite number of composite steps and arrive at a cut or $V$ according to the previous analysis of the intervals.

To get an estimate of bound set the starting point for the composite map be $t=x/s$ with $s>0$ and consider the integer polynomial 
\[
 P(t)=(t+j-1)(k-1-mt)-m.
\] 
The condition for being a fixed point is precisely $s^2P(x/s)=0$ as $t_\circ$ is the unique solution in $J_0$. In general $|P(t)|\ge s^{-2}$. The derivative of $P$ on $[0,1]$ is bounded in absolute value by $C=2m+|k-1-m(j-1)|$. By the mean value theorem one gets $|t-t_\circ|\ge 1/(Cs^2)$. If one makes $n$ composite steps staying inside $J_0$ then by expansion $\lambda^n/(Cs^2)\le |\eta^n(t)-t_\circ|<1$. Therefore the number of these steps is $O(1+\log s)$ when all parameters are fixed.

When $m=j(j-1)$ one has $H=1$ and $a=1+1/j$. The point $1$ goes to the cut $b$ after one return. On $J_0$ , we get 
\[
 1-\eta(t)=\frac{j(1-t)}{a-t}\ge m(1-t),
\]because $a-t<1/(j-1)$. Starting with a rational number $x/s<1$ the distance to $1$ is initially at least $1/s$. Consequently at most $O(1+\log s)$ composite steps can remain in $J_0$. The endpoint is expanding, with $\eta'(1)=j^2$, not parabolic.

Each composite step contains two return blocks. The initial preparation uses at most two $A$-steps and at most one additional return block before the composite rule or an exit test applies. For fixed parameters these finitely many integer matrix operations increase the initial height by at most a constant factor. Thus $s=O(\mathcal H_0)$, proving the stated bound. Every exit is decided by a cut test or invariance of $V$; the interior fixed point is decided by the polynomial test. Both outcomes terminate.
\end{proof}

\section{Periodic directions and exact resonances}\label{sec:periodic}
\subsection{A fixed direction of the two-step return}
\begin{thm}\label{thm:K3}
Suppose $j=k-m\ge2$ and $q=j-1$. The return word $BA$ admits a zero-free periodic direction if and only if $q^2\ge4m$. Under this condition zero-reachability is decidable.
\end{thm}
\begin{proof}
The $BA$ branch has return rule $f(t)=1+1/[m(a-t)]$ for $t<a$. A fixed point satisfies
\[
 m(t-1)(a-t)=1.
\]
Since $a=1+q/m>1$, every real solution lies in $(1,a)$. The maximum of the left-hand side is attained at $(1+a)/2$ and equals $q^2/(4m)$. Thus a solution exists exactly when $q^2\ge4m$. The intermediate state is $(-s,z)$ with $z>s>0$, and the next state is $(z,s-z)$, so neither has a zero coordinate. The solution is algebraic of degree at most two, and the corresponding return is admissible and avoids all cuts. Corollary~\ref{cor:worddecision} gives decidability, including equality, where the two roots coincide.
\end{proof}

\subsection{Exact resonances}
\begin{thm}\label{thm:resonance}
Suppose $q=k-m-1\ge0$ and $q=2\sqrt m\cos(\pi/h)$ for an integer $h\ge2$. Let $\mathcal E$ be the union of the directional orbits of the two horizontal rays. Then $\mathcal E$ consists of $4h$ distinct rays, includes all four coordinate-axis rays, and $G^{4h}$ is the identity. For every nonzero state $v$,
\[
 F^{4h}(v)=\begin{cases}
 m^{h-1}v,&[v]\in\mathcal E,\\
 m^hv,&[v]\notin\mathcal E.
 \end{cases}
\]
For positive integer parameters the possible resonances are exactly those in Table~\ref{tab:resonance}. Zero-reachability is decidable by checking at most $4h\le24$ original recurrence transitions, after checking the initial coordinates.
\end{thm}
\begin{proof}
Put $C=AB$, $D_0=BA$ and $\theta=\pi/h$. Both products have trace $q$ and determinant $m$. Define $S_0=0$, $S_1=1$ and $S_{i+1}=qS_i-mS_{i-1}$. Direct substitution gives
\[
 S_i=m^{(i-1)/2}\frac{\sin(i\theta)}{\sin\theta}\quad(i\ge1).
\]
In particular $S_i>0$ for $1\le i<h$, $S_h=0$ and $S_{h-1}=m^{(h-2)/2}$. The characteristic equations of the two products give, by induction,
\[
 C^i=S_iC-mS_{i-1}I,\qquad D_0^i=S_iD_0-mS_{i-1}I.
\]
Consequently $C^h=D_0^h=-m^{h/2}I$.

\emph{The boundary orbit.} Write $e_-=(-1,0)^{\mathsf T}$ and $e_+=(1,0)^{\mathsf T}$. For $1\le i<h$,
\[
 C^i e_-=\binom{m(S_i+S_{i-1})}{-mS_i}.
\]
These states lie in the open fourth quadrant. The next $B$-step has negative first coordinate and positive second coordinate $m(S_{i+1}+S_i)$, so the following step is $A$. At the initial horizontal ray the actual first step is $A$, not $B$, but $Ae_-=Be_-/m$. Thus the alternating calculation is valid up to this single positive factor, and
\[
 F^{2h}(e_-)=m^{h/2-1}e_+.
\]
Similarly, for $1\le i<h$,
\[
 D_0^i e_+=\binom{-S_i-mS_{i-1}}{kS_i}.
\]
These states lie in the open second quadrant. The next $A$-step has positive first coordinate and negative second coordinate $-(mS_i+S_{i+1})$, so the following step is $B$. The initial $A$-step is the actual boundary rule. Hence
\[
 F^{2h}(e_+)=m^{h/2}e_-.
\]
The first steps from $e_-$ and $e_+$ give the positive and negative vertical rays, respectively. All intermediate rays other than these vertical rays lie strictly in the indicated open quadrants. In particular there is no intervening horizontal ray in either half of the orbit. The first return of $[e_-]$ to itself therefore occurs at step $4h$. Bijectivity of $G$ implies that the $4h$ rays are distinct. Both horizontal rays belong to this single orbit, and $F^{4h}(e_\pm)=m^{h-1}e_\pm$. Since $F$ commutes with its iterates and is positively homogeneous, the same multiplier holds on every ray in $\mathcal E$.

\emph{Complementary sectors.} The rays of $\mathcal E$ partition the circle into open arcs. Each arc is mapped by $G$ onto another such arc, because $G$ preserves orientation and permutes $\mathcal E$. During $4h$ steps the branch word is constant on each open arc: a change of branch would require an intermediate horizontal ray, whose preimage belongs to $\mathcal E$. Let $P$ be the matrix product for this word on one arc.

The one sided limit of the word at the ends of the arc is the same as the real word along the arc except maybe for the two horizontal visits. Actually both horizontal visits are $A$. The inside of the arc is preserved under $G$. The upper semicircle is on different (opposite) oriented sides of the two horizontal rays. So in the limit word one of the two visits uses $B$ instead of $A$. At that visit $B(x,0)^{\mathsf T}=mA(x,0)^{\mathsf T}$, so positive homogeneity gives a factor $m$ relative to the actual boundary orbit. Therefore $P$ sends each endpoint vector to $m^h$ times itself. The endpoint vectors are linearly independent, since all four axis rays belong to $\mathcal E$ and consecutive rays have angular separation at most $\pi/2$. It follows that $P=m^hI$. This proves the interior multiplier and the identity for $G^{4h}$.

\emph{Integer parameters.} The number $2\cos(2\pi/h)=q^2/m-2$ is rational. It is also an algebraic integer, being the sum of a root of unity and its inverse. Hence it is an integer in $[-2,2)$. For $h\ge2$ the possible values are $-2,-1,0,1$, giving $h=2,3,4,6$, respectively. Conversely each of the conditions in Table~\ref{tab:resonance}, with $q\ge0$, gives the stated angle. Every directional orbit repeats after $4h$ steps, so checking the initial state and at most $4h$ original transitions decides whether an axis is reached. The zero state is decided immediately.
\end{proof}

\begin{table}[ht]
\centering
\caption{Exact integer resonance conditions.}\label{tab:resonance}
\begin{tabular}{ccc}
\toprule
$h$ & Condition ($q\ge0$) & Directional period\\
\midrule
2 & $q=0$ & 8\\
3 & $q^2=m$ & 12\\
4 & $q^2=2m$ & 16\\
6 & $q^2=3m$ & 24\\
\bottomrule
\end{tabular}
\end{table}
\begin{rem}
The period in Table~\ref{tab:resonance} is also the least period of every ray. Indeed, $G$ cyclically permutes the $4h$ boundary rays in a single cycle and preserves their circular order, so it permutes their complementary arcs in a single cycle as well. Directional periodicity does not imply periodicity of the integer states when $m>1$.
\end{rem}
\begin{rem}\label{rem:bbr}
For $m=1$ both determinants equal $1$ and $k=q+2$, so the condition $q=2\cos(\pi/h)$ reads $k=2(1+\cos(\pi/h))$. With $\mu=-(k+1)/2$ and $\lambda=(k-1)/2$ this is $\mu^2-\lambda^2=2(1+\cos(\pi/h))$, the periodicity condition with period $4h$ of Beardon, Bullett and Rippon \cite{BBR95}. The extension established here concerns the case $m>1$, including the boundary and interior multipliers $m^{h-1}$ and $m^h$, respectively, and the resulting bound of $4h$ transitions for zero-reachability.
\end{rem}

\section{An exact integer criterion for periodic words}\label{sec:tongue}
\subsection{Angular coordinates and admissibility}
Throughout this section assume Definition~\ref{def:hard}. Put
\[
 \theta=\arccos\frac{q}{2\sqrt m},\quad d=1+\frac{q}{2m},\quad r=\frac{\sin\theta}{\sqrt m}.
\]
Thus $0<\theta<\pi/2$. Define $\phi(t)\in(0,\pi)$ by $t=d+r\cot\phi(t)$. This is strictly decreasing. In particular $a=d+r\cot\theta$. Write $f(t)=1+1/[m(a-t)]$ and $g(t)=1/(k-mt)$ for the $BA$ and $B$ rules, respectively.
The cotangent subtraction identity, using $mr^2=\sin^2\theta$, gives
\[
 f(t)=d+r\cot(\phi(t)-\theta).
\]
For $t<a$ the angle on the right belongs to $(0,\pi)$, so no wrap occurs. For $v>b$, the algebraic expression $f(v)$ belongs to $(0,1)$ and its angle is $\phi(v)+\pi-\theta$; this expression is not an admissible $BA$ step at $v$.

\begin{lem}[Word length and admissibility]\label{lem:wordlength}
For $v>b$ put $\Psi(v)=\phi(g(v))-\phi(v)$. The word $B(BA)^p$ is a zero-free periodic word starting at $v$ if and only if $\Psi(v)=p\theta$. In that event $\pi-\theta<p\theta<\pi$.
\end{lem}
\begin{proof}
An admissible word starts with $g(v)<0$ and each subsequent $BA$ step subtracts $\theta$ from the angle. This proves necessity. Conversely, if $\Psi(v)=p\theta$, the angles before the $p$ successive $BA$ steps are $\phi(v)+(p-i)\theta$, $0\le i<p$. They belong to $(\theta,\pi)$, so all inputs are below $a$. The intermediate coordinates are nonzero: a $BA$ step at $t<a$ has intermediate state $(-s,z)$ with $z>s>0$, and output $(z,s-z)$. The initial $B$ step at $v>b$ has both coordinates negative. The final direction is $v$, proving sufficiency. Since $g(v)<0<f(v)$, monotonicity of $\phi$ gives $\Psi(v)>\pi-\theta$, and its definition gives $\Psi(v)<\pi$.
\end{proof}
Consequently $p=\lfloor\pi/\theta\rfloor$, and no such word exists at $\theta=\pi/h$ for an integer $h$. These are precisely the resonances of Theorem~\ref{thm:resonance} within this zone. In the remainder of the proof of Theorem~\ref{main:B} we therefore restrict attention to the nonresonant case; there $m\ge2$ and $q\ge2$, since $q=1$ forces the resonance $(k,m)=(3,1)$.

\subsection{The exact range of the angle difference}
Put $Q(t)=(t-d)^2+r^2=t^2-(1+a)t+b$. Differentiation gives $\phi'(t)=-r/Q(t)$. For $w=v-b>0$, $g(v)=-1/(mw)$, and
\[
 \Psi'(v)=r\left(\frac1{Q(v)}-\frac1{mw^2 Q(g(v))}\right).
\]
Its sign is that of $N(mw)$, where
\[
 N(W)=aW^2+2(1-1/m)W+1-b,
\]
as follows by expanding $mw^2Q(g(v))-Q(v)=N(mw)/m$. Since $a>0$, $b>1$ and $N'(W)>0$ for $W>0$, the quadratic $N$ has exactly one positive root $W_*$, and $\Psi$ has a unique critical point $v_*=b+W_*/m$. Thus $\Psi$ decreases and then increases, attaining its unique minimum $\Psi_{\min}$. The endpoint limits are $\pi-\phi(b)$ and $\phi(0)$, respectively. In the nonresonant hard zone $m\ge2$, so $2d-b=1-1/m>0$ and the second limit exceeds the first (compare $\arctan(r/d)$ and $\arctan(r/(b-d))$). Hence
\begin{equation}\label{eq:Drange}
 \Psi((b,\infty))=[\Psi_{\min},\phi(0)).
\end{equation}

\subsection{The trace condition}
Let $C=AB$ and define the determinant-one matrices
\[
 M(x)=\cos x\,I+\frac{\sin x}{\sin\theta}(C/\sqrt m-\cos\theta\,I).
\]
The characteristic equation gives $M(x+y)=M(x)M(y)$ and $M(p\theta)=C^p/m^{p/2}$. In the angular coordinate, $M(x)$ subtracts $x$ modulo $\pi$ on unoriented lines: indeed in the basis with columns $(d,-1)^{\mathsf T},(r,0)^{\mathsf T}$ it acts on $(\sin\phi,\cos\phi)^{\mathsf T}$ by the rotation matrix with rows $(\cos x,-\sin x)$ and $(\sin x,\cos x)$. Put $T(x)=\operatorname{tr}(M(x)B/\sqrt m)$. Direct multiplication yields
\[
 T(x)=-\frac{(\sqrt m+1/\sqrt m)\sin(x+\theta)+\sin(x+2\theta)}{\sin\theta}.
\]
In particular $T(\pi-\theta)=1$. The case $q=1$ in the hard zone forces $m=1,k=3$, a resonance already excluded. For $q\ge2$ and $\pi-\theta<x<\pi$, we have
\[
 \sin\theta\,T'(x)\ge (\sqrt m+1/\sqrt m)\cos\theta-1
 =\frac{(q-2)m+q}{2m}>0.
\]
At the minimum $v_*$ of $\Psi$, the line map of $M(\Psi_{\min})B/\sqrt m$ fixes $v_*$. Its derivative in the angle coordinate is one: the output angle locally is $\phi(g(v))-\Psi_{\min}$, and $\Psi'(v_*)=0$ gives $\phi'(g(v_*))g'(v_*)=\phi'(v_*)$. For a determinant-one matrix fixing a line with eigenvalue $\lambda$, the derivative in a local line coordinate is $1/\lambda^2$ (use a basis with first vector on that line). Thus $\lambda^2=1$ and the trace is $\pm2$. Since $\Psi_{\min}>\pi-\theta$ and $T$ is strictly increasing, $T(\Psi_{\min})>1$, so $T(\Psi_{\min})=2$. For nonresonant $p=\lfloor\pi/\theta\rfloor$ this proves
\[
 p\theta\ge \Psi_{\min}\quad\Longleftrightarrow\quad T(p\theta)\ge2.
\]
Together with \eqref{eq:Drange}, this is the exact two-edge criterion.

\subsection{Integer formulation and proof of \texorpdfstring{Theorem~\ref{main:B}}{the main theorem}}
The sequence $S_i$ of Theorem~\ref{main:B} satisfies $S_i=m^{(i-1)/2}\sin(i\theta)/\sin\theta$ for $i\ge1$. Its first nonpositive term after $S_1$ occurs at $i=p+1$; hence the integer definition of $p$ terminates and gives $\lfloor\pi/\theta\rfloor$. Resonance is exactly $S_{p+1}=0$. By the characteristic equation,
\[
 C^p=S_p C-mS_{p-1}I,\qquad
 \operatorname{tr}(C^pB)=(m-kq)S_p+mkS_{p-1}=\tau.
\]
Thus $T(p\theta)\ge2$ is equivalent to $\tau>0$ and $\tau^2\ge4m^{p+1}$.
For the other edge, apply $C^p$ to $(0,-1)^{\mathsf T}$. In the angular basis above its second coordinate is a strictly negative factor times $\sin(\phi(0)-p\theta)$. On the other hand this coordinate is $-E$, where $E=(k-1)S_p-mS_{p-1}$. Since $\phi(0)-p\theta\in(-\pi,\pi)$, $E>0$ is equivalent to $p\theta<\phi(0)$. This proves all four conditions of Theorem~\ref{main:B} in both directions. 
This gives a computable positive eigenvalue direction of $C^pB$ which has algebraic degree at most two.
Corollary~\ref{cor:worddecision} gives effective decidability, including the repeated-eigenvalue case. No complexity bound for this initial-state algorithm is asserted.

\begin{rem}[Sufficient angular margins]
For fixed $p\ge2$, put $c_1=1/[(p+1)\sin(\pi/(p+1))]$ and $c_2=1/p$. The sufficient conditions
\[
 \frac\pi{p+1}+\frac{c_1}{\sqrt m}<\theta<\frac\pi p-\frac{c_2}{\sqrt m}
\]
follow from the endpoint test $\pi-\phi(b)<p\theta<\phi(0)$. Indeed $\theta-\phi(b)\le (b-a)/r=1/(\sqrt m\sin\theta)$ by the derivative bound, and $\pi-\phi(0)=\arctan(r/d)<1/\sqrt m$. The stated margins imply both endpoint inequalities. These are sufficient only; the integer criterion is exact.
\end{rem}

\subsection{A bound on consecutive composite returns}
In the hard zone $m<j(j-1)$, so the invariant region $V$ of Theorem~\ref{thm:K71} is not available. The following lemma, which uses $L$, $H$ and $\eta$ from Section~\ref{sec:invariant}, records a uniform restriction on the composite word that is replaced there by invariance.
\begin{lem}\label{lem:repetition}
If $j\ge2$ and $m<j(j-1)$, put $\varepsilon=\min\{L,H-1\}$. Then $\varepsilon>0$ and the number of consecutive admissible repetitions of the composite word $BA\cdot BAA$ is at most
\[
 \left\lceil\frac{1}{j(j-1)\varepsilon}\right\rceil.
\]
\end{lem}
\begin{proof}
We have $L>0$ and $H>1$. The range of allowed values (admissible domain) is the whole interval $J_0=(L,H)$ and not the intersection with $(0,1)$. The function $\eta(t)-t$ is convex on $[L,H]$ because $\eta''(t)=2/(a-t)^3>0$. It takes the value $-L$ and $1-H$ at the endpoints. So we have $\eta(t)-t\le-\varepsilon$ on $J_0$. For $n$ consecutive composite moves to be possible the $n$ input values must be in $J_0$ and each input is smaller than the previous one by at least $\varepsilon$. Therefore $(n-1)\varepsilon<H-L=1/[j(j-1)]$ which proves the claim. 
\end{proof}
This lemma deals with repetition of a single word but does not provide an algorithm for all other cases.

\section{Modular obstructions and arithmetic termination}\label{sec:arith}
\subsection{Primitive states and modular traps}
Given a non-zero integer vector $v$, $\operatorname{prim}(v)$ is defined as $v$ divided by the positive common divisor of its components. By homogeneity one can pass to $\operatorname{prim}(v)$ at each step without affecting zero reachability. The operation $A$ keeps primitiveness and given a primitive vector $(x,y)$ the common divisor after applying $B$ step is 
\[
 \gcd(y,mx+ky)=\gcd(y,m).
\]
Define eligible primes to be those primes $\ell$ such that $\ell\mid m$ and $\ell$ does not divide $k(k-1)$. Let $D$ be the product of all maximal powers of eligible primes in $m$.

\begin{lem}[Modular trap]\label{lem:trap}
If $\ell$ is an eligible prime then from a primitive state whose projection reduce in terms of mod $\ell$ is in 
\[
 \mathcal L_\ell=\{(1:-k),(-k:k-1),(k-1:1)\}
\] one cannot reach the axes.
\end{lem}
\begin{proof}
None of these values are zero modulo $\ell$. Under $B$ they go to $(1:-k)$ mod $\ell$ and under $A$ they are just cycled among themselves. In the latter case the first output coordinate is non-zero mod $\ell$ and thus when normalizing we divide by a unit modulo $\ell$. This also happens for $A$ since it has determinant 1. This can be shown by induction.
\end{proof}

\begin{lem}[Forced cancellation]\label{lem:cancel}
For a primitive $B$-entry state such that neither the state nor its normalised $B$ output falls into any of the traps, the normalisation factor $g_v=\gcd(y,m)$ is divisible by $D$.
\end{lem}
\begin{proof}
Let $e=v_\ell(m)$ and $s=v_\ell(y)$ for some eligible prime and $y<0$. Then if $s<e$ the valuation of the gcd is $s$. The normalized (After dividing both output coordinates by $\ell^s$) output will have first component a unit and the second component congruent to minus $k$ times the first mod $\ell$. Removing the remaining unit factor does not make change in the projective reduction. Hence this would be in a trap which is impossible. So $s\ge e$ for all eligible primes and we get $D\mid g_v$.
\end{proof}

\subsection{Return words and determinants}
\begin{lem}\label{lem:wordcount}
If $D>1$ then there are at most $2n+1$ different time order sequences of $n$ zero free return blocks. 
\end{lem}
\begin{proof}
With $D>1$ that forces $k\ge2$ and hence $a>0$. In order to count just extend the return formulas for $t=0$ ($BA$ formula (note $0<a$)) but do not include $a,b$. The three intervals separated by $a,b$ are mapped one-to-one (bijectively onto) to $(1,\infty)$, $(0,1)$ and $(-\infty,0)$. So the extended partial function is one-to-one. For a word of length $n$ delete the preimages of $a,b$ at depths $0,\ldots,n-1$ if they exist (at most removed points $2n$ such preimages as they are unique if they exist). On the rest of the intervals the first $n$ branches are fixed by continuity of the branches and induction. Excluding the zero producing values will only decrease the number of words.
\end{proof}

If two primitive entry states $v_i,v_j$ have followed the same $n$ return blocks and no zero or trap then let $P$ be their common matrix product and $g_i,g_j$ the product of normalisation factors. We have $\det P=m^n$, and
\[
 g_i g_j\det(v_{i+n},v_{j+n})=m^n\det(v_i,v_j).
\]
From Lemma~\ref{lem:cancel} we see that for all admissible primes with exponent $e$ in $m$ the left hand side is divisible by $\ell^{2ne}$. Therefore \begin{equation}\label{eq:detdiv}
 D^n\mid\det(v_i,v_j).
\end{equation}
If this is zero then the primitive entry states are equal (both have negative second coordinate so cannot be on opposite rays) which means that we have found a zero free future (if the part in between is already known).

\subsection{Quadratic growth}
Put $Q_0(x,y)=x^2+xy+y^2$, with matrix $H_0=\left(\begin{smallmatrix}1&1/2\\1/2&1\end{smallmatrix}\right)$. Direct multiplication gives $A^{\mathsf T}H_0A=H_0$ and
\[
 B^{\mathsf T}H_0B=\begin{pmatrix}m^2&m(2k-1)/2\\m(2k-1)/2&k^2-k+1\end{pmatrix}.
\]
The eigenvalues of $H_0^{-1}B^{\mathsf T}H_0B$ are positive, with product $m^2$ and sum
\[
 T_B=\frac43(m^2+k^2-k+1-mk+m/2).
\]
Putting $X=m-1$, $Y=k-1$ gives $T_B-2m=\frac43(X^2-XY+Y^2)\ge0$. The bigger eigenvalue is given by $\rho_B=(T_B+\sqrt{T_B^2-4m^2})/2\ge m$. Diagonalizing the symmetric positive definite form via $H_0^{1/2}$ gives $Q_0(Bv)\le\rho_B Q_0(v)$. As there is only one $B$ step and at most two $A$ steps per return we get, along returns meeting neither a zero nor a trap, \[
 Q_0(v_i)\le R^i Q_0(v_0),\qquad R=\max(1,\rho_B/D^2).
\]
We also have the relation for the quadratic form 
\[
 |\det(u,v)|\le \frac2{\sqrt3}\sqrt{Q_0(u)Q_0(v)}.
\]

\subsection{Explicit termination and proof of \texorpdfstring{Theorem~\ref{main:C}}{the main theorem}}
\begin{thm}\label{thm:arithbound}
If $D>1$ and $\rho_B<D^{5/2}$, zero-reachability is decidable. Starting at a primitive $B$-entry state $v_0$, at most $3N_*+1$ return blocks are required, where
\[
 C_0=\frac2{\sqrt3}Q_0(v_0)\sqrt R,\qquad
 N_*=1+\left\lfloor\frac{\log C_0}{\log(D/R^2)}\right\rfloor.
\]
\end{thm}
\begin{proof}
The start point and the possible $A$ moves at the beginning until the first $B$ move can be verified. In each step verify if there is a zero in the current configuration and if there is a suitable trap in the basic configurations (which requires a finite number of modular checks). If there is a zero then YES otherwise if there is a trap or if the current basic configuration was already visited then NO.
The hypothesis implies $R^2<D$: if $R=1$ this is $D>1$, and otherwise $R^2=\rho_B^2/D^4<D$. Since $Q_0$ is a positive definite integer form, $Q_0(v_0)\ge1$, so $C_0\ge 2/\sqrt3>1$. Hence the displayed bound is well defined, $N_*\ge1$, and $(D/R^2)^{N_*}>C_0$. 
The value $R\ge1$ ensures that $R^{(i+j)/2}$ is nondecreasing in $i+j$. It is used below. 

If there are no such exits after $3n+1$ blocks where $n=N_*$ then there are two of the $2n+2$ initial positions $0,\ldots,2n+1$ giving the same word of length $n$ by Lemma~\ref{lem:wordcount}. For the indices $i<j$, we have $i+j\le4n+1$. So to get 
\[
 0<|\det(v_i,v_j)|\le C_0 R^{2n}<D^n,
\]
which is positive because there is no initial primitive state repeated. This is in contradiction to \eqref{eq:detdiv}. Hence an exit occurs within the stated bound. There is no assumption on existence of a periodic direction. It is not necessary to compute logarithms for the algorithm one can find an integer $n$ above the strict bound by exact computations.
\end{proof}

For the integer test of Theorem~\ref{main:C} put $Z=D^{5/2}$. As $\rho_B\ge m$ we have that if $\rho_B<Z$ then $D^5>m^2$. In this case $z\mapsto z+m^2/z$ is an increasing function for $z>m$ and therefore we get \[
 \rho_B<Z\quad\Longleftrightarrow\quad T_B<Z+m^2/Z.
\] 
This leads after multiplication by $Z$ and squaring to $T_B^2D^5<(D^5+m^2)^2$. Using $3T_B=J$ in Theorem~\ref{main:C} we arrive at the exact form of the test \[
 D>1,\qquad D^5>m^2,\qquad J^2D^5<9(D^5+m^2)^2.
\] Note that the second condition is necessary to decide on the correct branch of the square root. All tests are integer tests. Proof of Theorem~\ref{main:C} is completed here.

\section{Combined decidable classes and computational coverage}\label{sec:combined}
\subsection{Prime parameters and a composite extension}
In the strip $0<q<2\sqrt m$, with $m\ge11$, substitution of $k=m+q+1$ gives
\[
 T_B=\tfrac43(m^2+mq+m/2+q^2+q+1)<3m^2.
\]
Indeed, after division by $m^2$ the upper bound is
$\frac43(1+2/\sqrt m+9/(2m)+2/m^{3/2}+1/m^2)<3$;
this expression decreases with $m$ and is less than $3$ at $m=11$ (one may use $\sqrt{11}>3$).

\begin{proof}[Proof of Theorem~\ref{main:D}]
For prime $m\ge11$, the regions $k\le m$, $k=m+1$, and $q\ge2\sqrt m$ are covered by Theorem~\ref{main:A}, Theorem~\ref{thm:resonance}, and Theorem~\ref{thm:K3}, respectively. In the remaining strip, $1\le q<q+1<m$, since $2\sqrt m+1<m$ for $m\ge11$. Thus $m$ divides neither $k$ nor $k-1$, and $D=m$. We have $\rho_B\le T_B<3m^2<m^{5/2}$, so Theorem~\ref{main:C} applies.

For $m=2,3,5,7$, it suffices to test the integer values $k=m+q+1$ with $1\le q$ and $q^2<4m$. Applying the six exact predicates (Appendix~\ref{app:repro}) gives the following finite table; all other $k$ are covered by the preceding non-strip criteria.
\[
\begin{array}{c|c|c}
m & q\text{ tested} & k\text{ outside uniform criteria}\\\hline
2&1,2&\varnothing\\
3&1,2,3&6\\
5&1,2,3,4&8,9,10\\
7&1,2,3,4,5&\varnothing
\end{array}
\]
The fixed words for $(8,5)$ and $(10,5)$ have lengths $61$ and $80$, respectively. Their matrix traces are $306474594091$ and $1109400656553125$, and determinants are $5^{32}$ and $5^{42}$. 
The sign check for their quadratic eigenvectors confirms admissible zero-free periodic directions (Appendix~\ref{app:cert}). So corollary~\ref{cor:worddecision} applies also to these two cases. The remaining cases are $(6,3)$ and $(9,5)$.
\end{proof}

\begin{cor}[Composite case]
Let $m\ge11$ and $0<q<2\sqrt m$. Set $g=m/D(k,m)$. If $m>9g^5$, then zero-reachability is decidable.
\end{cor}
\begin{proof}
From the hypothesis we get $\sqrt m>3g^{5/2}$ and $D>1$ (if $D=1$, then $g=m$ which contradicts the assumption). Thus \[
 \rho_B\le T_B<3m^2<(m/g)^{5/2}=D^{5/2}.
\] By theorem~\ref{main:C} this follows. Observe that $g$ depends on both parameters.
\end{proof}

\subsection{Combined decision procedure}
Check the initial coordinates for zero before dispatching to the first applicable row below. For each row the complete procedure from before is used and not just the membership test.
\begin{center}
\small
\begin{tabular}{p{.30\linewidth}p{.56\linewidth}}
\hline
Criterion & Procedure and bound\\\hline
Theorem~\ref{main:A} (Theorem~\ref{thm:U1}) & polynomial bit-time.\\
Theorem~\ref{thm:resonance} & at most $4h\le24$ original transitions.\\
Theorem~\ref{thm:K3} & effective decision.\\
Theorem~\ref{thm:K71} & $O(1+\log\mathcal H_0)$ returns for fixed parameters.\\
Theorem~\ref{main:B} & integer membership test; effective decision.\\
Theorem~\ref{main:C} (Theorem~\ref{thm:arithbound}) & at most $3N_*+1$ returns after first entry; explicit, not necessarily sharp.\\
$(8,5),(10,5)$ & Fixed certificates and Corollary~\ref{cor:worddecision}: effective decision.\\\hline
\end{tabular}
\end{center}
Otherwise output OUTSIDE ESTABLISHED CRITERIA. Note this is not a NO for zero reachability. It is a terminating YES/NO algorithm for the union of the above cases.

\subsection{Exact computational coverage}
We enumerate all $1\le k,m\le M$ using the six uniform integer predicates implemented in \texttt{exact\_coverage.py} (Appendix~\ref{app:repro}). Every applicable predicate is recorded; the two sporadic certificates are excluded from these counts. The partition lemma ensures that all uncovered pairs lie in the hard zone.
\begin{table}[ht]
\centering
\caption{Exhaustive coverage by the six uniform criteria.}
\begin{tabular}{rrrrr}\hline
$M$ & Covered (all) & Hard zone & Covered (hard) & Residual\\\hline
30&884&76&60&16\\
100&9906&561&467&94\\
300&89711&3152&2863&289\\
1000&999016&20058&19074&984\\\hline
\end{tabular}
\end{table}
At $M=1000$, the hard-zone coverage is $19074/20058$ (approximately $95.09\%$). The overall coverage is $99.9016\%$. Individual and exclusive percentages below use all $10^6$ pairs as denominator; exclusive means exactly one predicate holds.
\begin{table}[ht]
\centering
\caption{Individual and exclusive coverage at $M=1000$ (percent, rounded).}
\begin{tabular}{lrr}\hline
Criterion & Individual & Exclusive\\\hline
Theorem~\ref{main:A}&50.05&23.069\\
Theorem~\ref{thm:resonance}&0.11&0.107\\
Theorem~\ref{thm:K3}&45.88&32.563\\
Theorem~\ref{thm:K71}&1.96&0.891\\
Theorem~\ref{main:B}&1.79&0.856\\
Theorem~\ref{main:C}&42.42&0.114\\\hline
\end{tabular}
\end{table}
The arithmetic criterion is of interest independently of its exclusive coverage: it supplies a termination argument without a periodic direction. These finite counts measure the coverage of the proved criteria, not the decidability status of pairs outside them.

\section{Limitations and open problems}\label{sec:open}
Let $\mathcal R$ be the set of positive integer parameter pairs satisfying none of the six uniform criteria in Section~\ref{sec:combined}. By Lemma~\ref{lem:partition}, $\mathcal R$ is contained in the hard zone. 
The combination includes the two known (certified) cases $(8,5)$ and $(10,5)$. So the parameters which are not covered by the methods described here are given by $\mathcal R\setminus\{(8,5),(10,5)\}$. Membership in this set does not imply undecidability. 

There are 984 elements in the uniform residual set for $1\le k,m\le1000$. Two of them are added by the above certificates so there are still 982 elements left. No conclusion about densities can be drawn from the above. In the list of the uniform residual set there are 676 pairs with even $m$ and 308 with odd $m$. The reason why $2$ cannot be used in the test is simply because $2\mid k(k-1)$ always holds. But this does not provide much insight into the problem of the distribution of the residual pairs. 

Note that Theorem~\ref{main:B} talks about one specific kind of periodic word rather than all possible periodic directions. Hence this theorem cannot be used to prove non-existence. The bound in Theorem~\ref{thm:arithbound} is explicit but is not claimed to be sharp. For the initial-state procedure obtained from Theorem~\ref{main:B}, we establish effective decidability without a complexity bound.

\begin{quote}
\textbf{Question 1.} Is zero-reachability decidable for every positive integer parameter pair $(k,m)$ and every integer initial state?
\end{quote}

The prime-parameter result leaves two concrete cases outside our arguments.
\begin{quote}
\textbf{Question 2.} Is zero-reachability decidable for all integer initial states when $(k,m)=(6,3)$? What about $(k,m)=(9,5)$?
\end{quote}
Neither question is settled by the finite coverage computations. The present results give terminating decision procedures on explicit parameter classes, rather than a decision procedure for the unrestricted family.

\appendix
\section{Exact periodic-direction certificates}\label{app:cert}
Each certificate is a chronological word over $\{A,B\}$ of length $N$, read left to right, with matrix product $P_N$ (the last letter applied last). Let $\tau=\operatorname{tr}P_N$ and $\Delta=\tau^2-4\det P_N$. The candidate direction is the eigenvector
\[
 v=\bigl(2(P_N)_{12},\;(P_N)_{22}-(P_N)_{11}+\sqrt{\Delta}\bigr)^{\mathsf T}
\]
(here $(P_N)_{12}\neq0$ in both cases) or its negative, for the eigenvalue $(\tau+\sqrt\Delta)/2>0$. Its coordinates lie in $\Z[\sqrt\Delta]$. Starting from $v$, the $N$ transitions are simulated exactly: the sign of $\alpha+\beta\sqrt\Delta$ with $\alpha,\beta\in\Z$ is decided by the signs of $\alpha,\beta$ and, if they differ, by comparing $\alpha^2$ with $\beta^2\Delta$. The certificate is accepted when no coordinate vanishes and the branches actually taken reproduce the word. Corollary~\ref{cor:worddecision} then applies.

\medskip
\noindent$(k,m)=(8,5)$: $N=61$, $32$ letters $B$, $\det P_N=5^{32}$, \[\tau=306474594091,\qquad \Delta=794419361695360553781.\]
\begin{center}\small \texttt{BAABABABBABABBABABAABABABBABABBABABBABAB}\\ \texttt{AABABABBABABBABABAABA}\end{center}

\noindent$(k,m)=(10,5)$: $N=80$, $42$ letters $B$, $\det P_N=5^{42}$, \[\tau=1109400656553125,\qquad \Delta=321275114987576574090908203125.\]
\begin{center}\small \texttt{BABABABABABABBABABABABABABBABABABABABABB}\\ \texttt{ABABABABABABBABABABABABABBABABABABABABAA}\end{center}
Both certificates are verified by \texttt{certify.py}. 
The certificate words are stored in the file \texttt{certificate\_words.txt}. No floating-point computation is involved.

\section{Computational reproducibility}\label{app:repro}
All theorem-membership tests and certificate decisions use exact integer arithmetic in Python. Floating-point computations are confined to descriptive numerical output, the drawing of Figure~\ref{fig:regions} and an optional candidate-discovery mode of \texttt{certify.py}; they do not enter any mathematical decision. Runtimes were measured with Python~3.13 on a 2-core Intel Xeon (2.3\,GHz).
\begin{center}
\small
\begin{tabular}{p{.24\linewidth}p{.54\linewidth}r}
\toprule
Script & Purpose and expected output & Time (s)\\
\midrule
\texttt{exact\_coverage.py 1000} & Six predicates on $1\le k,m\le1000$; union $999{,}016$, hard zone $19{,}074/20{,}058$, residual $984$, none outside the hard zone & 1.7\\
\texttt{certify.py} & Fixed certificates of Appendix~\ref{app:cert}; both CERTIFIED & $<0.1$\\
\texttt{crossval.py 150} & Theorem~\ref{main:B} and Theorem~\ref{thm:K3} against exact eigenvector simulation; $1289/1289$ and $3068/3068$ agree & 0.1\\
\texttt{crossval2.py 80} & All word lengths $p\le 2p_{\mathrm{rec}}+5$; only the recurrence value certifies, exactly when Theorem~\ref{main:B} holds ($508$ pairs) & 0.5\\
\texttt{fig\_regions\_vec.py} & Figure~\ref{fig:regions} & 1.6\\
\bottomrule
\end{tabular}
\end{center}
The residual list for $M=1000$ is provided as \texttt{residual\_M1000.csv}. The cross-validation scripts check the integer criteria against an independent implementation; the word-length check is bounded, while the unrestricted statement is Lemma~\ref{lem:wordlength}.

\bibliographystyle{alphaurl}
\bibliography{references}
\end{document}